\documentclass[sigconf,natbib=true,anonymous=false,nonacm,balance=false]{acmart}
\usepackage{tabularx}
\usepackage{arydshln}
\usepackage{listings}
\usepackage{url}
\usepackage{subcaption}
\usepackage{enumitem}
\setlist[itemize]{leftmargin=*,labelindent=0pt}
\newcommand{\showURL}[1]{\unskip}
\edef\savedtopnumber{\arabic{topnumber}}
\newcommand{\ndcg}{nDCG@10}
\newcommand{\tablefont}{\fontsize{9}{11}\selectfont}
\title{BlitzRank++ with Decision Models: Effective Reranking at Lower Cost}
\author{Sahel Sharifymoghaddam}
\affiliation{\institution{University of Waterloo}\department{David R. Cheriton School of Computer Science}\city{Waterloo}\country{Canada}}
\email{sahel.sharifymoghaddam@uwaterloo.ca}
\author{Jimmy Lin}
\affiliation{\institution{University of Waterloo}\department{David R. Cheriton School of Computer Science}\city{Waterloo}\country{Canada}}
\email{jimmylin@uwaterloo.ca}
\renewcommand{\shortauthors}{Sharifymoghaddam and Lin}
\begin{document}
\begin{abstract}
Decision models such as Jev return probabilities over explicit answer options, allowing retrieved candidates to be judged through relevance grades or direct choices.
We show that these models are effective and efficient rerankers out of the box, without task-specific fine-tuning.
Across TREC DL, BEIR, BRIGHT, and Mr. TyDi, the cheapest tested decision model, pplx-decider, exceeds Cohere Rerank 5 Pro and Voyage rerank-3, two hosted pointwise rerankers from fall 2026, by 1.8 and 0.6 points in four-benchmark average \ndcg{}, respectively, at only 59\% and 52\% of their API cost.
To achieve these results, we pair decision rerankers with BlitzRank++, our enhanced version of the BlitzRank scheduling algorithm, which adaptively selects candidate subsets and uses score gaps and a cycle-breaking margin to resolve conflicting comparisons while preserving near ties.
Our experiments indicate that decision models generally achieve higher effectiveness at lower per-query cost than the tested generative listwise rerankers.
We also show that prompt formulation and window size strongly affect reranking effectiveness (up to 10.4 points in mean DL \ndcg{}).
Across all six decision models, graded scoring outperforms yes/no scoring and setwise choice at every common tested window size; grading candidates in shared context generally outperforms isolated grading, while pairwise choice can approach graded scoring's effectiveness but costs significantly more.
\end{abstract}
\maketitle

\section{Introduction}
Reranking serves as the second stage in a conventional retrieval pipeline~\cite{ma2024finetuning}.
It seeks a permutation of a retrieved candidate set $C$ that maximizes relevance to a query $q$.
Reranking methods differ in how they assess candidates.
In \emph{pointwise reranking}, each query--candidate pair is evaluated independently, and candidates are sorted by their scores~\cite{nogueira2019bert,zhang2025qwen3embedding}.
This allows parallel inference but repeats the query and any prompting instructions for every candidate.
In \emph{listwise reranking}, multiple candidates are judged together, providing shared context for comparison that can improve relevance estimates~\cite{sun2023rankgpt,rankvicuna2023}.
In this setting, when the full candidate pool cannot fit in one inference call, a scheduler must combine comparisons of smaller, often overlapping subsets.
Overlaps repeat candidate text and increase token cost; when a later comparison depends on an earlier result, the resulting dependency chain adds latency.
In this work, we study these trade-offs for decision models used as rerankers.

Decision models, also called System One models, return probabilities over binary answers, discrete choices, or ordered grades without generating a textual answer sequence~\cite{dinzinger2026,gruber2026}.
Given a query and candidate subset, we can ask these models for relevance grades or direct preferences.
We measure the effectiveness of the resulting ranked lists with \ndcg{}.
Token cost per query is our primary efficiency measure, with latency as a secondary measure.

\begin{figure*}[!t]
\centering
% Reuse the existing graphics; scale both panels equally and stack legend entries.
% Trim order: left, bottom, right, top; all distances are PDF points.
\makebox[\textwidth][c]{%
\raisebox{-0.5\height}{\scalebox{0.935}{%
\hbox{%
\includegraphics[trim=6.5bp 23.54bp 276bp 1.5bp,clip]{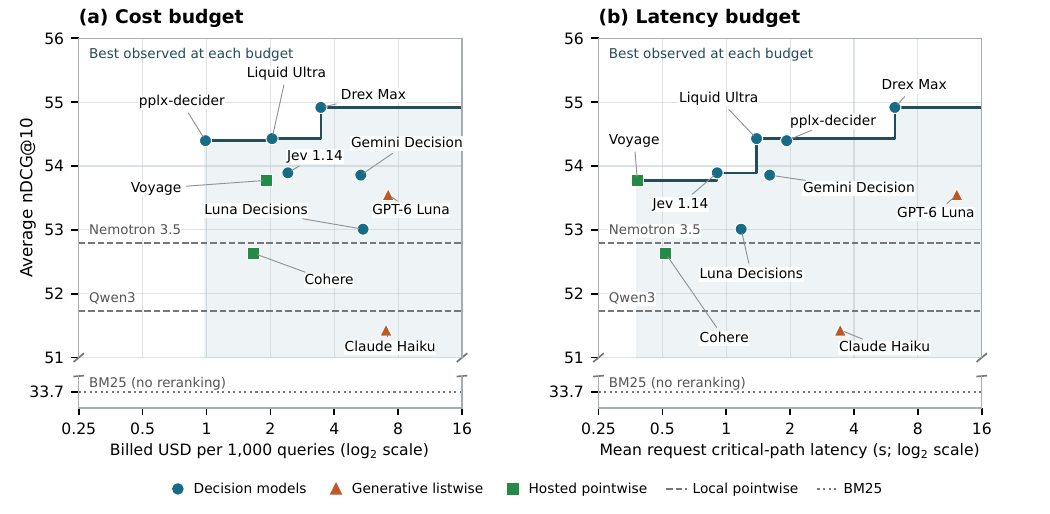}%
\hspace{8bp}%
\includegraphics[trim=262bp 23.54bp 26bp 1.5bp,clip]{figures/efficiency_quality.pdf}%
}%
}}%
\hspace{8bp}%
\raisebox{-0.5\height}{\vbox{%
\hbox{\includegraphics[trim=80bp 7.54bp 355bp 230bp,clip]{figures/efficiency_quality.pdf}}%
\kern6bp
\hbox{\includegraphics[trim=156bp 7.54bp 270bp 230bp,clip]{figures/efficiency_quality.pdf}}%
\kern6bp
\hbox{\includegraphics[trim=241bp 7.54bp 192bp 230bp,clip]{figures/efficiency_quality.pdf}}%
\kern6bp
\hbox{\includegraphics[trim=320bp 7.54bp 119bp 230bp,clip]{figures/efficiency_quality.pdf}}%
\kern6bp
\hbox{\includegraphics[trim=392bp 7.54bp 79bp 230bp,clip]{figures/efficiency_quality.pdf}}%
}}%
}
\Description{Two panels with square grid cells show hosted rerankers and step curves for the best observed effectiveness within each cost or latency budget.
Both panels include horizontal effectiveness references for the locally served Qwen3 and Nemotron 3.5 reranker models and BM25, with a broken vertical axis separating BM25.
Direct model labels and a shared group legend to the right identify the systems; both horizontal axes use matching base-two logarithmic ticks.}
\caption{Best observed effectiveness within (a) API-cost and (b) estimated request-latency budgets.
Steps trace the best hosted-model result at each budget; points show each hosted model's selected configuration.
Effectiveness is the four-benchmark Average in Table~\ref{tab:headline}; cost and latency average over all 3,381 queries.
Horizontal references show the locally served Qwen3 and Nemotron 3.5 reranker models and BM25 in both panels, without assigning them API cost or request latency; the vertical axes resume at 51 above the break.
Latency accounts for parallel comparisons.}
\label{fig:efficiency}
\end{figure*}

Our goal is to help practitioners choose reranking models and configurations that suit their effectiveness, cost, and latency requirements, informed by comparisons of recent models (Figure~\ref{fig:efficiency}).
To make decision models faster and more effective rerankers, we pair them with \emph{BlitzRank++}, our enhanced version of the BlitzRank scheduling algorithm~\cite{blitzrank2026}.

We first select prompt formats and comparison-window sizes on the TREC DL19--23 tracks~\cite{craswell2020overview,craswell2021overview,craswell2022overview,craswell2023overview,craswell2023overviewdl23} using effectiveness and token cost.
We then tune BlitzRank++'s margin threshold to resolve conflicting comparisons while preserving near ties.
These settings then remain frozen for the BEIR~\cite{thakur2021beir}, BRIGHT~\cite{bright2024}, and Mr. TyDi~\cite{mrtydi2021} benchmarks, covering domain-specific, reasoning-intensive, and multilingual retrieval.
We also evaluate generative listwise models from frontier providers at similar input-token prices, using BlitzRank++ to schedule both model families.
Decision models generally outperform these generative baselines at lower per-query cost and latency.
Our experiments show that these gains depend on prompt design and other configurations.
To summarize, our contributions are:
\begin{itemize}
\item \textbf{Effective decision reranking without fine-tuning.}
We show that decision rerankers generally outperform the tested generative listwise models at lower cost and latency, while hosted pointwise rerankers remain faster.
\item \textbf{BlitzRank++.}
An enhanced listwise scheduler that resolves conflicting preferences using score gaps and a cycle-breaking margin while preserving near ties.
\item \textbf{Systematic study of decision prompting for reranking.}
We compare graded scoring (GS), yes/no scoring (YN), pairwise choice (PC), and setwise choice (SC) across window sizes, finding that GS outperforms YN and SC at matched windows, while PC can be competitive but costs more.
With ten-candidate windows, shared context improves GS and YN over isolated scoring for almost all models (Figure~\ref{fig:formats}).
\end{itemize}

\section{Background and Related Work}
\label{sec:background}
\paragraph{Generative listwise rerankers.}
Large language models (LLMs) can express a listwise ranking as a sequence of candidate identifiers in decreasing relevance order~\cite{sun2023rankgpt,rankvicuna2023}.
Some approaches generate explicit reasoning before the ranking and train this ability through supervised fine-tuning and reinforcement learning~\cite{reasonrank2026}.
Other approaches train with ranking supervision and, when available, sort candidate-identifier logits from the first output position, reducing generation latency~\cite{first2024,firstmistral2024}.

\paragraph{Ranking from model scores.}
Probability-based reranking predates current decision interfaces.
MonoT5 scores relevance tokens~\cite{monot52020}, and graded labels extend binary relevance prompting~\cite{beyondyesno2024}.
Pairwise choice compares two candidates~\cite{prp2024}, while setwise choice selects from a larger subset~\cite{setwise2024}.
Inconsistent comparisons are a known issue in language-model ranking~\cite{rankfusion2024}.
Using comparison strength to resolve ranking conflicts has precedents in Ranked Pairs, Schulze, and Split Cycle~\cite{tideman1987,schulze2011,splitcycle2023}.

\paragraph{Decision models as rerankers.}
Decision-model reranking improves on BM25 in Portuguese web and legal retrieval~\cite{portuguese2026}.
Zhuang et al.~\cite{beyondranking2026} show that calibration aligns relevance probabilities more closely with human judgments and transfers across TREC DL datasets, with mixed results across BEIR domains.
DecisionRank distills listwise rankings from a generative teacher, whereas Instinct-Reranker independently scores candidates and applies a fixed relevance-score threshold~\cite{decisionrank2026,instinct2026}.
With matched backbones, reranker fine-tuning outperforms decision fine-tuning at 0.6--9B parameters and ties at 27B~\cite{dinzinger2026}.
Competitiveness also depends on candidate length, workload, latency, and memory use~\cite{li2026systems}.

In this work, we compare available pointwise rerankers, decision models, and generative listwise LLMs with input-token prices similar to those of the decision models.
We study their practical effectiveness, cost, and latency trade-offs without training new models.
We comprehensively study six decision models across up to thirteen prompt-format and window-size configurations, then compare their selected settings with four pointwise rerankers and two generative listwise baselines on 3,381 queries from 24 datasets spanning domain-specific, reasoning-intensive, and multilingual retrieval.
The pointwise baselines include three releases from fall 2026~\cite{voyage2026rerank3,cohere2026rerank5,nemotron2026,nemotroncard2026}.

Concurrent with our work, Ebrahimi et al.~\cite{ebrahimi2026} study Jev and Gruber~\cite{gruber2026} studies 19 decision models, using selected prompt formats, window sizes, and datasets.
They report competitive effectiveness at lower cost than GPT-4o-mini and commercial rerank APIs, respectively.
Shared-context gains vary by model size and candidate order~\cite{gruber2026,dinzinger2026}.
In our experiments, shared-context graded scoring improves on isolated scoring for all six models with suitable window sizes.
However, sequential inference dependencies remain a barrier under strict latency requirements.

Scheduling methods address this overhead: BlitzRank reuses comparison evidence to reduce token cost and expedite convergence~\cite{blitzrank2026}, while BracketRank organizes groups of candidates into winner and loser elimination brackets that support parallel comparisons~\cite{bracketrank2026}.
In this work, we use a modified BlitzRank schedule that executes independent initial comparisons in parallel, following the concurrent variant evaluated by \citet{dealrank2026}.
This parallel execution shortens the dependency chain while preserving the original schedule's comparisons and token use.

\section{BlitzRank++}
\label{sec:blitzrank}
For query $q$, let $C$ be the retrieved candidate set and $k$ the requested ranking cutoff.
Each comparison orders a subset $S_r\subseteq C$ of size $s\leq w$, where $w$ is the maximum comparison-window size.
When numerical answers are available, $f_r(u)$ denotes the relevance score assigned to candidate $u$ in comparison round $r$.

\begin{figure*}[!t]
\centering
% Crop the two panels at the display scale of the original full-width inclusion.
\makebox[\textwidth][c]{%
\includegraphics[trim=8bp 4bp 263bp 4bp,clip,scale=1.00804]{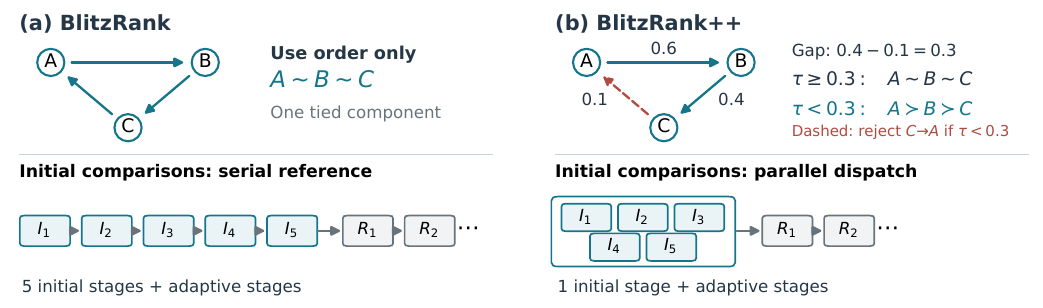}%
\hspace{8bp}%
\includegraphics[trim=263.5bp 4bp 5.8bp 4bp,clip,scale=1.00804]{figures/cycle_example.pdf}%
}
\Description{Side-by-side comparison of BlitzRank and BlitzRank++.
The upper row shows the original policy treating a three-candidate cycle as one tied component, and BlitzRank++ resolving it only when the reverse-path strength exceeds the opposing edge strength by more than tau.
The lower row contrasts serial execution of five initial comparisons with their parallel dispatch in one stage, followed by adaptive comparisons.}
\caption{BlitzRank versus BlitzRank++ (illustrative).
Top: BlitzRank ties all three candidates; BlitzRank++ rejects $C\to A$ only when $0.4-0.1>\tau$.
Bottom: five initial comparisons cover 100 candidates in disjoint subsets of 20, followed by adaptive comparisons $R_i$.
BlitzRank++ uses the parallel dispatch supported by BlitzRank.}
\label{fig:cycle}
\end{figure*}

BlitzRank adaptively selects subsets, records their local orderings as directed preferences, and reuses transitive evidence to identify the top-$k$ candidates~\cite{blitzrank2026}.
The original BlitzRank treats candidates connected by cyclic preferences as a tied group (a strongly connected component); each candidate outside a cycle forms its own group.
BlitzRank++ uses the numerical answers to remove a conflicting preference only when the opposing evidence is stronger by more than a model-specific margin $\tau$.

\paragraph{Resolving conflicting orders.}
A directed path $u\leadsto v$ expresses a direct or transitive preference for ranking $u$ above $v$.
Each edge in this path records a direct comparison.
When repeated comparisons support the same direction, the edge weight is their maximum observed nonnegative score gap:
\begin{equation}
 \delta_{uv}=\max_{r:\,u\succ_r v}\max\{0,f_r(u)-f_r(v)\},
 \label{eq:strength}
\end{equation}
Here $u\succ_r v$ follows the local ordering in round $r$, with exact score ties preserving the incoming candidate order.
A path is as strong as its weakest edge: $A\to B\to C$ in Figure~\ref{fig:cycle}b has strength $\min(0.6,0.4)=0.4$.
When multiple paths connect two candidates, we take the maximum strength:
\begin{equation}
 b(u,v)=\max_{P:u\leadsto v}\ \min_{e\in P}\delta_e.
 \label{eq:path}
\end{equation}
After each comparison, we rebuild the graph using all observations.
We retain edges outside cycles and process each cyclic component's edges from strongest to weakest; equal-strength edges are ordered by the original BM25 rank of their source candidate, then their destination candidate.
An edge $u\to v$ creates a cycle if an accepted reverse path $v\leadsto u$ exists.
We reject the edge only when the strongest reverse path is stronger by more than $\tau$:
\begin{equation}
 b(v,u)-\delta_{uv}>\tau.
 \label{eq:reject}
\end{equation}
If no reverse path exists, or the strength difference is at most $\tau$, the edge is retained.
Remaining cycles are handled as tied components by BlitzRank++.
The reverse edge $C\to A$ in Figure~\ref{fig:cycle}b is therefore rejected when $0.4-0.1>\tau$.
Setting $\tau=\infty$ recovers the original cycle policy.

\paragraph{Parallel initial comparisons.}
We follow the subset selection policy in BlitzRank's released implementation.\footnote{\href{https://github.com/ContextualAI/BlitzRank/tree/076018cf6153608203029e29562c36f50273b348/blitzrank/engine/algorithms/tournament_graph}{BlitzRank commit \texttt{076018c}}.}
It first excludes groups whose order relative to every other group is already known.
Among the remaining groups, it prioritizes those with the fewest candidates outside the group known to rank above them, then the fewest known to rank below them.
Remaining ties preserve the original retrieval order.
It selects up to $w$ groups in this priority order, taking the earliest candidate in retrieval order from each.
These implementation details differ from the paper's group-level reach counts and fixed-ID tie-breaking rule~\cite{blitzrank2026}.
Since uncompared candidates have zero counts in both directions, for $|C|\geq w$ the first $\lfloor |C|/w\rfloor$ comparisons use disjoint full windows fixed by the input ranking.
Our implementation dispatches these comparisons in parallel, shortening the dependency chain by $\lfloor |C|/w\rfloor-1$ stages relative to serial execution of the original algorithm, with unchanged comparison inputs and token use.
For example, as shown in Figure~\ref{fig:cycle}, for 100 candidates and $w=20$, five comparisons occupy one stage, saving four sequential stages.
Any leftover candidates enter subsequent adaptive comparisons.

\section{Experimental Setup}
\label{sec:setup}

\subsection{Query Selection and Retrieval Setup}
The study includes all 308 judged queries from TREC DL19--23: DL19 (43 queries), DL20 (54), DL21 (53), DL22 (76), and DL23 (82)~\cite{craswell2020overview,craswell2021overview,craswell2022overview,craswell2023overview,craswell2023overviewdl23}.
The BEIR evaluation includes TREC-COVID (50), TREC-News (57), and Robust04, NFCorpus, SciFact, SCIDOCS, and FiQA (200 each)~\cite{thakur2021beir}.
The BRIGHT tasks are Earth Science (116), Psychology (101), Robotics (101), LeetCode (142), Pony (112), and TheoremQA-Questions (194)~\cite{bright2024}.
Mr. TyDi v1.1 contributes 200 test queries from each of six languages: Arabic, Russian, Korean, Thai, Telugu, and Swahili~\cite{mrtydi2021}.

To limit API evaluation costs, we retain all eligible queries when a dataset has at most 200; otherwise, we randomly sample 200 eligible queries without replacement using fixed dataset-specific seeds.\footnote{Python's \texttt{random.Random} uses \texttt{e31-headline|beir-<dataset>} for BEIR and \texttt{e33-mrtydi-test|mrtydi-<lang>} for Mr. TyDi.}
A query is eligible if it has at least one positive relevance judgment in the benchmark and at least one BM25 retrieval result.
This selection yields 1,107 of 2,627 BEIR queries, all 766 BRIGHT queries, and 1,200 of 5,003 Mr. TyDi queries.
Including DL, the study uses 3,381 of 8,704 judged queries across 24 datasets.

\paragraph{First-stage retrieval.}
All experiments rerank the top 100 candidates retrieved by BM25; shorter retrieved lists are retained without padding.
We use Pyserini's default BM25 configuration for BEIR, BRIGHT, and Mr. TyDi ($k_1=0.9$, $b=0.4$)~\cite{lin2021pyserini}, following its collection-specific two-click reproduction commands.\footnote{Pyserini reproduction commands: \href{https://castorini.github.io/pyserini/2cr/beir.html}{BEIR}, \href{https://castorini.github.io/pyserini/2cr/bright.html}{BRIGHT}, and \href{https://castorini.github.io/pyserini/2cr/mrtydi.html}{Mr. TyDi}.}
For DL, we reuse the RankLLM BM25 candidate runs~\cite{sharifymoghaddam2025rankllm}.
Every model receives the same frozen candidate pool and text for each query.
Query and candidate texts are capped at 1,024 \texttt{cl100k} tokens in all experiments except the margin study, which uses 512 tokens.

\subsection{Models and Prompt Formats}
\label{sec:models}
We evaluate six decision models: Jev 1.14, Liquid d1.2-ultra, GPT-6 Luna Decisions, Gemini Decision 1, pplx-decider-v1.2, and Drex Max.\footnote{
Model pages: \href{https://openrouter.ai/typesafe/jev-1.14}{Jev 1.14}, \href{https://openrouter.ai/liquid/d1.2-ultra}{Liquid d1.2-ultra}, \href{https://openrouter.ai/openai/gpt-6-luna-decisions}{GPT-6 Luna Decisions}, \href{https://openrouter.ai/google/gemini-decision-1}{Gemini Decision 1}, and \href{https://openrouter.ai/perplexity/pplx-decider-v1.2}{pplx-decider-v1.2} on OpenRouter; \href{https://console.nace.ai/docs/drex/reference/models}{Drex Max} on Nace.}
We access all hosted models through OpenRouter for consistent API routing in the latency comparison.
For Drex Max's prompt-configuration study in Section~\ref{sec:formats}, we use Nace's direct API, which supports up to 512 questions per request, compared with OpenRouter's limit of 16.\footnote{\url{https://console.nace.ai/docs/drex/reference/limits}.}
Table~\ref{tab:models} lists model names, provider links, API identifiers or local checkpoints, parameter counts (when available), and token prices as of December 10, 2026.

\paragraph{Decision prompts.}
For a query $q$ and candidate subset $S$, with $s=|S|$, the shared state contains the query and all candidate texts.
Each format orders candidates by decreasing score; exact ties preserve their incoming order, which is initially the BM25 order.
Figure~\ref{fig:formats} compares the four formats below; Appendix~\ref{app:prompts} gives examples.

\begin{itemize}
\item \textbf{Graded scoring (GS).}
This format asks for each candidate's relevance using four ordered levels, from irrelevant ($g=0$) to perfectly relevant ($g=3$).
In comparison round $r$, candidate $u$ receives its expected grade,
\begin{equation}
 f_r(u)=\sum_{g=0}^{3}g\,P_r(g\mid q,u,S_r).
 \label{eq:grade}
\end{equation}

\item \textbf{Yes/no scoring (YN).}
This format asks a yes/no (\texttt{noul}) relevance question per candidate and uses $f_r(u)=P_r(\mathrm{yes}\mid q,u,S_r)$.
We test GS and YN with shared context and in isolation, where each request contains only the query and one candidate.
Isolated-scoring requests can run in parallel, and the returned scores are sorted once to produce the final ranked list.

\item \textbf{Pairwise choice (PC).}
This format asks all $s(s-1)/2$ two-option choice questions within the shared state and scores each candidate by its mean probability of winning against the other candidates.
We omit isolated requests for individual pairs because repeating each candidate for every pairing incurs substantial token cost, making this approach uncompetitive with cheaper prompt formats.

\item \textbf{Setwise choice (SC).}
This format asks which candidate in $S$ is most relevant and uses each candidate's returned option probability as its score.
\end{itemize}

\paragraph{Generative and pointwise models.}
The generative listwise baselines are GPT-6 Luna and Claude Haiku 5.5, both with low reasoning effort~\cite{routeluna,routehaiku}.
We select these variants to keep input-token prices comparable to those of the decision models.
More capable family members, such as GPT-6 Sol and Claude Opus 5.5, may offer stronger listwise reranking, but their substantially higher token prices fall outside this cost range~\cite{openrouter2026pricing}.
We prompt GPT-6 Luna and Claude Haiku 5.5 to return candidate identifiers in decreasing relevance order using RankLLM's \href{https://github.com/castorini/rank_llm/blob/04bb16edc1df06894e5022cd77d2371b4a5bb8e9/src/rank_llm/rerank/prompt_templates/qwen_thinking_template.yaml}{\texttt{qwen\_thinking} template at commit \texttt{04bb16e}} (permutation generation, PG).
Their generated permutation directly supplies the local order.
The pointwise baselines are Voyage rerank-3~\cite{voyage2026rerank3}, Cohere Rerank 5 Pro~\cite{cohere2026rerank5}, Qwen3-Reranker-8B~\cite{zhang2025qwen3embedding}, and Nemotron-3.5-Rerank-8B~\cite{nemotron2026,nemotroncard2026}.
Each uses its own scoring interface and recommended input format: Voyage and Cohere return native relevance scores, Qwen3 uses its native template for yes/no scoring, and Nemotron 3.5 uses its query--candidate template and raw relevance logit.

\subsection{Scheduling and Threshold Selection}
\label{sec:scheduling}
Both decision and generative listwise models use BlitzRank++ (Section~\ref{sec:blitzrank}) for subset selection and parallel dispatch, with retrieval cutoff $k=10$ and a limit of 50 comparisons per query.
The generative baselines return orderings rather than relevance scores, so they use the original cycle policy ($\tau=\infty$).

\paragraph{Comparison-window sizes.}
GS and YN use $w\in\{1,10,20,50\}$, with $w=1$ denoting isolated scoring; pairwise choice uses $w\in\{10,20\}$ and setwise choice uses $w\in\{4,10,20\}$.
Liquid's limit of 128 questions per request restricts pairwise choice to $w=10$ (45 questions), since $w=20$ requires 190 questions.
These give twelve configurations for Liquid and thirteen for each other decision model; generative listwise models use $w\in\{10,20,50\}$.

\paragraph{Choosing the threshold grid.}
We tune the margin after selecting each decision model's prompt format and window size on DL.
The same candidate can receive different relevance scores for the same query across requests because the other candidates in the shared context change and model responses can also vary.
We use this variation to set a model-specific scale for the margin: small differences between opposing comparison strengths may reflect score fluctuations and should be retained as near ties.
Using the initial DL runs for the selected configuration, we compute the standard deviation of each candidate--query pair's grades across the windows in which it appears, retaining pairs observed in at least two windows.
We average these deviations to obtain $\sigma$ for that model and window size, then compare $\tau\in\{0,\sigma/2,\sigma,\infty\}$: zero tolerance, two tolerances scaled by score variation, and the original cycle policy.
For margin selection, we maximize $\Delta e/\mathrm{cost}$ under the effectiveness filter in Section~\ref{sec:formats}, using a 0.1-point tolerance.
The selected margins remain fixed across benchmarks (Table~\ref{tab:headline}); Section~\ref{sec:cycles} reports the results.

\begin{table}[t]
\centering\tablefont
\caption{Retrieval effectiveness (nDCG@10 $\times100$) on 24 datasets: five DL tracks, seven BEIR collections, six BRIGHT tasks, and six Mr. TyDi languages.
Columns report benchmark means; Avg. gives their equal-weight mean.
Settings are selected on DL.
GS/YN/PG denote graded scoring, yes/no scoring, and permutation generation; subscripts give window size $w$, and parentheses give the cycle margin ($\infty$: original cycle policy).
Per-dataset results appear in Table~\ref{tab:collections}; Table~\ref{tab:models} lists model identifiers.}
\label{tab:headline}
\setlength{\tabcolsep}{1.5pt}
\begin{tabular}{@{}ll@{\hspace{6pt}}c@{\hspace{6pt}}*{4}{c}@{}}
\toprule
Model & Setting & DL & BEIR & BRIGHT & Mr.~TyDi & Avg. \\
\midrule
BM25 & --- & 39.3 & 39.6 & 14.8 & 41.2 & 33.7 \\
\noalign{\vskip 2pt}\hdashline\noalign{\vskip 1pt}
\multicolumn{7}{c}{\textit{Decision models}} \\[1pt]
Jev & GS$_{20}$ $(0.142)$ & 63.8 & 55.7 & 29.2 & 66.9 & 53.9 \\
Liquid & GS$_{20}$ $(0.106)$ & 64.7 & 56.6 & 27.9 & \textbf{68.5} & 54.4 \\
Luna-D & GS$_{20}$ $(0.227)$ & 62.3 & 54.5 & 28.5 & 66.7 & 53.0 \\
Gem-D & GS$_{10}$ $(0.060)$ & 64.7 & 55.4 & 28.6 & 66.7 & 53.9 \\
pplx & GS$_{10}$ $(0.103)$ & \textbf{65.0} & 56.7 & 28.9 & 67.0 & 54.4 \\
Drex & GS$_{10}$ $(0.147)$ & 64.7 & 56.6 & \textbf{29.9} & \textbf{68.5} & \textbf{54.9} \\
\noalign{\vskip 2pt}\hdashline\noalign{\vskip 1pt}
\multicolumn{7}{c}{\textit{Generative listwise rerankers}} \\[1pt]
Luna & PG$_{10}$ $(\infty)$ & 63.8 & 55.1 & 28.4 & 66.9 & 53.6 \\
Haiku & PG$_{20}$ $(\infty)$ & 62.3 & 53.4 & 23.6 & 66.4 & 51.4 \\
\noalign{\vskip 2pt}\hdashline\noalign{\vskip 1pt}
\multicolumn{7}{c}{\textit{Pointwise rerankers}} \\[1pt]
Voyage & Native & 64.2 & 56.1 & 26.8 & 67.9 & 53.8 \\
Cohere & Native & 63.8 & 54.8 & 27.1 & 64.8 & 52.6 \\
Qwen3 & YN$_1$ & 60.6 & 54.7 & 23.8 & 67.8 & 51.7 \\
Nem. 3.5 & Logit$_1$ & 62.3 & \textbf{57.2} & 23.4 & 68.3 & 52.8 \\
\bottomrule
\end{tabular}
\end{table}

\subsection{Evaluation Protocol}
We report \ndcg{} multiplied by 100, averaging first over queries within each dataset and then equally over datasets within each benchmark.
The Average column in Table~\ref{tab:headline} and effectiveness in Figure~\ref{fig:efficiency} give equal weight to the four benchmark means.
The main comparison uses one run per model and dataset.
We study run-to-run variation on DL in the ablation in Section~\ref{sec:stability}.
API cost is the recorded charge divided by the number of queries.
Latency is the estimated request critical path: the longest initial parallel comparison plus subsequent sequential comparisons, averaged over all 3,381 queries.
It includes network and provider time, excluding local queueing and throttling.
We also measure scheduling efficiency through \emph{comparison count}, the total number of subset comparisons, and \emph{dependency chain depth}, the number of sequential stages on the longest dependency path.
Along this path, comparisons in each stage must wait for the preceding stage to finish.
Higher \ndcg{} and lower cost or latency are preferable.
Unless otherwise stated, bold marks the best displayed mean in each column, including ties.

\section{Experimental Results}
\label{sec:results}
Section~\ref{sec:headline} compares effectiveness, API cost, and latency at each model's selected setting.
Sections~\ref{sec:formats} and~\ref{sec:cycles} examine prompt-format and window-size selection, then cycle-margin selection.
Section~\ref{sec:stability} assesses run-to-run stability.

\subsection{Effectiveness, Cost, and Latency}
\label{sec:headline}
Table~\ref{tab:headline} reports reranking effectiveness across the four benchmarks using each model's selected configuration.
Except on BEIR, where Nemotron 3.5 achieves the highest effectiveness, decision rerankers lead on the other three benchmarks.
In fact, with the exception of Luna Decisions, all five other decision models have higher averages than every tested non-decision reranker.
The best model varies across benchmarks.

\paragraph{Cost and effectiveness favor decision reranking.}
Figure~\ref{fig:efficiency} shows the effectiveness--efficiency trade-off by plotting the best observed effectiveness within each API-cost or request-latency budget.
In panel~(a), the entire budget frontier consists of decision rerankers.
All six decision models cost less per query than either generative baseline, and five also achieve higher average effectiveness.
Among the hosted models, pplx-decider is the cheapest tested reranker, whereas Drex achieves the highest average \ndcg{} at a higher cost.
Notably, pplx-decider is more effective than both hosted pointwise rerankers at 41--48\% lower API cost.

\begin{table}[t]
\caption{Mean comparison count $m$ and dependency chain depth $h$ on the same 3,381 queries as Table~\ref{tab:headline}.
With $p$ initial parallel comparisons, $h=1+m-p$ for $m>0$ (zero for singleton pools).
Bold marks the lowest means for $m$ and $h$.}
\label{tab:call_depth}
\centering\tablefont
\setlength{\tabcolsep}{1pt}
\begin{tabular}{@{}l*{8}{c}@{}}
\toprule
 & \multicolumn{6}{c}{\textit{Decision models}} & \multicolumn{2}{c}{\textit{Generative}} \\
 & Jev & Liquid & Luna-D & Gem-D & pplx & Drex & Luna & Haiku \\
\midrule
$w$ & 20 & 20 & 20 & 10 & 10 & 10 & 10 & 20 \\
$m$ & 6.5 & 6.5 & 6.4 & 13.5 & 13.2 & 13.3 & 13.1 & \textbf{6.3} \\
$h$ & 2.6 & 2.6 & 2.5 & 4.6 & 4.4 & 4.5 & 4.2 & \textbf{2.4} \\
\bottomrule
\end{tabular}
\end{table}

\paragraph{Latency still favors hosted pointwise reranking.}
Figure~\ref{fig:efficiency}b shows that both hosted pointwise rerankers are faster than every scheduled decision configuration.
They evaluate each candidate independently, allowing all candidate evaluations to run in parallel with a dependency chain depth of one.
BlitzRank++ runs its initial comparisons in parallel, but each later subset depends on earlier results and must wait.
Table~\ref{tab:call_depth} reports comparison counts and dependency chain depths, with row minima in bold.
Selected configurations average 2.4--2.6 stages at $w=20$, versus 4.2--4.6 at $w=10$.

Decision models return scores directly, avoiding the delay of autoregressively generating reasoning text and a ranking sequence.
Five of the six decision configurations are faster than both generative listwise baselines; Drex is faster than Luna but slower than Haiku.
Neither generative baseline extends the observed frontier in either panel.
Qwen3 and Nemotron 3.5 provide effectiveness references, but comparable serving measurements are required to place them on either budget axis.

\subsection{Prompt Format and Window Size}
\label{sec:formats}
\begin{figure*}[!t]
\centering
\includegraphics[width=\textwidth]{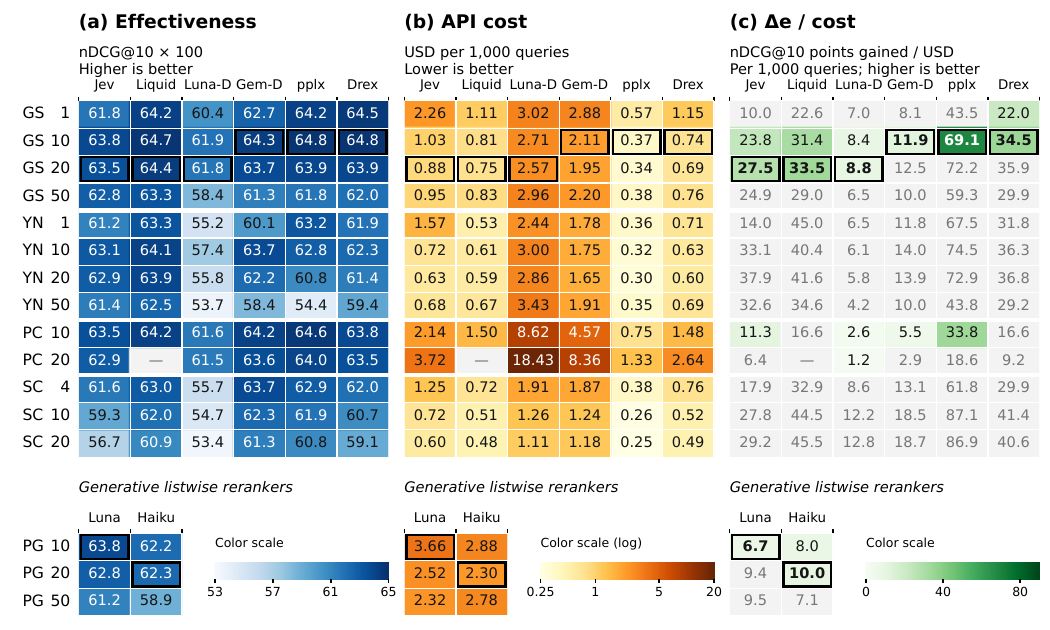}
\Description{Three heatmaps share prompt-format and window-size labels and show effectiveness, API cost, and effectiveness point gain over BM25 per cost for six decision and two generative models.
Outlined cells identify the selected configuration for each model.
In the third panel, gray cells fail the effectiveness filter; each outlined cell maximizes gain per cost among the remaining configurations.}
\caption{DL prompt-format and window-size selection with 1,024-token inputs: (a) nDCG@10 ($\times100$); (b) API cost in USD per 1,000 queries; (c) nDCG@10 point gain over BM25 per unit cost.
Rows show graded scoring (GS), yes/no scoring (YN), pairwise choice (PC), setwise choice (SC), and permutation generation (PG), with window size $w$.
Outlines mark configurations selected before margin tuning; gray cells in (c) fail the effectiveness filter.
Eligible configurations are within 0.5 nDCG@10 points of the model's best and not significantly worse under a paired $t$-test ($p\geq0.05$).
Only the cost color scale is logarithmic.}
\label{fig:formats}
\end{figure*}
Figure~\ref{fig:formats} shows how prompt format and window size affect reranking effectiveness (a), API cost (b), and effectiveness point gain over BM25 per unit cost (c).

\paragraph{Effectiveness (a).}
Graded scoring outperforms yes/no scoring and setwise choice at every common window size for every decision model.
Ebrahimi et al.~\cite{ebrahimi2026} also find graded scoring generally stronger than yes/no scoring for Jev with shared candidate context.
All three formats return probabilities; their difference lies in predicting relevance grades, binary relevance, or a single winner.
GS$_{10}$ is the strongest configuration for all six models, with GS$_{20}$ the next-best shared-context GS configuration.
Isolated graded scoring (GS$_1$) and the largest window (GS$_{50}$) are both less effective: additional context helps only up to a point.
Yes/no scoring generally favors intermediate windows too, although pplx performs best with isolated YN$_1$.
Pairwise choice approaches graded scoring in effectiveness but costs more.

Setwise choice favors the smallest tested window, SC$_4$, for every model.
Larger windows require a distribution over the single best candidate to also order a larger set of less-preferred candidates.
For Jev and Luna Decisions, more options receive exactly zero probability, leaving ties that preserve the incoming order.
Other models lose effectiveness without exact-zero ties.
Winner probabilities therefore provide a less effective ordering as the number of candidates increases.

\paragraph{Cost (b).}
Despite different model prices, cost falls from $w=1$ to 10 to 20 in ten of twelve combinations of GS or YN with six decision models.
Only YN with Liquid and Luna Decisions favors $w=1$.
Shared context amortizes query, instruction, and GS rubric text.
However, $w=50$ costs more in all twelve cases despite fewer comparisons.
Candidate appearances average 125--132 per query at $w=20$, versus 150 at $w=50$.
In the latter case, extra repeated candidate text outweighs the savings from fewer query and instruction repetitions.

Pairwise choice requires 45 questions at $w=10$ and 190 at $w=20$, compared with ten and twenty questions for GS or YN.
This quadratic growth makes PC$_{20}$ the most expensive configuration where supported; Liquid's most expensive is PC$_{10}$.
Setwise choice uses one question without a grading rubric and costs less than GS or YN at the same shared window size.
SC$_{20}$ is cheapest for every decision model, but at a substantial effectiveness loss.
The generative models show why window size must be selected separately for each model: Luna becomes cheaper as the window grows but loses effectiveness, whereas Haiku achieves both its highest effectiveness and lowest cost at PG$_{20}$.

\paragraph{Selecting the winning configuration (c).}
For every model, we first retain configurations within 0.5 \ndcg{} points of its highest five-track DL mean and not significantly worse under a two-sided stratified paired $t$-test ($p\geq0.05$).
We use equal track weights and Welch--Satterthwaite degrees of freedom.
The remaining configurations are excluded (gray cells in Figure~\ref{fig:formats}c).
Among eligible configurations, we maximize $\Delta e/\mathrm{cost}$---the best ``bang for your buck''---and outline the winners in Figure~\ref{fig:formats}.
Here $\Delta e=e-e_0$ is the \ndcg{} point gain over BM25, computed from unrounded model ($e$) and BM25 ($e_0$) effectiveness; cost is USD per 1,000 queries.
Latency is excluded from selection.
This rule selects GS$_{20}$ for Jev, Liquid, and Luna Decisions and GS$_{10}$ for Gemini Decision, pplx, and Drex; eligible PC configurations lose on cost.
For the generative baselines, it selects PG$_{10}$ for Luna and PG$_{20}$ for Haiku.
Luna's cheaper larger windows fall outside the effectiveness tolerance; Haiku's PG$_{10}$ and PG$_{20}$ both qualify, and cost favors PG$_{20}$.

\subsection{Cycle-Margin Selection}
\label{sec:cycles}
Under the original cycle policy ($\tau=\infty$), DL queries contain 2.5--3.6 tied groups on average, and the mean largest group contains 4.8--14.8 candidates across models (Table~\ref{tab:cycles}a).
The measured score spread $\sigma$ ranges from 0.103 to 0.227 on the 0--3 grade scale, supporting a model-specific tolerance for conflicting preferences.

\begin{table}[t]
\caption{Cycle-margin study on DL19--23 (512-token inputs), using the selected prompts and windows.
(a) Mean tied-group count / mean largest-group size (candidates).
Tied groups contain at least two candidates; cycle-free graphs contribute zero groups and size one.
(b) Mean nDCG@10 ($\times100$); bold marks selected margins.
$\sigma$ is the measured score spread; $\tau=\infty$ is the original policy.}
\label{tab:cycles}
\centering\tablefont
\setlength{\tabcolsep}{3pt}
\begin{tabular}{@{}l*{6}{l}@{}}
\toprule
 & Jev & Liquid & Luna-D & Gem-D & pplx & Drex \\
 & GS$_{20}$ & GS$_{20}$ & GS$_{20}$ & GS$_{10}$ & GS$_{10}$ & GS$_{10}$ \\
\midrule
$\sigma$ & 0.142 & 0.106 & 0.227 & 0.119 & 0.103 & 0.147 \\
\midrule
\multicolumn{7}{c}{\textit{(a) Tied groups per query / largest-group size}} \\[2pt]
$\tau=\infty$ & 3.3/10.9 & 3.6/12.0 & 2.5/14.8 & 2.8/5.3 & 3.0/5.2 & 3.0/4.8 \\
$\tau=0$ & 0.7/1.8 & 0.0/1.0 & 0.6/1.8 & 0.0/1.0 & 0.0/1.0 & 0.0/1.0 \\
$\tau=\sigma/2$ & 3.4/5.6 & 3.9/6.4 & 3.3/7.5 & 2.2/3.4 & 2.4/3.6 & 2.3/3.5 \\
$\tau=\sigma$ & 3.6/7.8 & 3.9/9.1 & 3.2/10.1 & 2.6/4.3 & 2.8/4.4 & 2.8/4.1 \\
\midrule
\multicolumn{7}{c}{\textit{(b) Effectiveness: nDCG@10}} \\[2pt]
$\tau=\infty$ & 63.4 & 64.4 & 61.8 & 64.3 & 64.8 & 64.5 \\
$\tau=0$ & 63.8 & 64.7 & 62.4 & 64.7 & 64.8 & 64.5 \\
$\tau=\sigma/2$ & 63.8 & 64.7 & 62.4 & \textbf{64.7} & 65.0 & 64.7 \\
$\tau=\sigma$ & \textbf{63.8} & \textbf{64.7} & \textbf{62.3} & 64.5 & \textbf{65.0} & \textbf{64.8} \\
\bottomrule
\end{tabular}
\end{table}

Table~\ref{tab:cycles}b reports DL effectiveness for the threshold grid defined in Section~\ref{sec:scheduling}.
Both positive margins outperform the default $\tau=\infty$ for every model; switching between them changes mean \ndcg{} by at most 0.2 points.
The selected margins (bold in Table~\ref{tab:cycles}b) improve mean \ndcg{} by 0.2--0.5 points, modest gains that exceed the decision models' five-run standard deviations, reported as 0.0--0.1 points in Section~\ref{sec:stability}.

Table~\ref{tab:cycles}a shows that every tested finite margin reduces the mean largest tied group, with a 15--36\% reduction at the selected margins.
For Jev, Liquid, and Luna Decisions, the original largest groups average about 11--15 candidates.
Breaking cycles in these larger groups can split them into several smaller tied groups, explaining why their counts increase at the selected margins.
Higher effectiveness therefore does not require eliminating every cycle.
Zero tolerance removes all cycles for four models but never outperforms the best tested positive margin for any model.
This supports allowing for score variation when resolving conflicts.

\subsection{Run-to-Run Stability}
\label{sec:stability}
\begin{table}[t]
\caption{Run-to-run stability over 5 runs of each selected DL configuration on 308 queries.
Cells report mean $\pm$ sample SD of nDCG@10 ($\times100$).
The Mean column summarizes the equal-weight five-track average computed within each run.
}
\label{tab:repeats}
\centering\tablefont
\setlength{\tabcolsep}{1pt}
\begin{tabular}{@{}l*{6}{l}@{}}
\toprule
Model & DL19 & DL20 & DL21 & DL22 & DL23 & Mean \\
\midrule
\multicolumn{7}{c}{\textit{Decision models}} \\[1pt]
Jev & 74.3$\pm$0.4 & 72.0$\pm$0.3 & 72.0$\pm$0.2 & 52.0$\pm$0.4 & 49.2$\pm$0.2 & 63.9$\pm$0.1 \\
Liquid & 74.2$\pm$0.4 & \textbf{73.1}$\pm$0.1 & 71.5$\pm$0.2 & 53.5$\pm$0.1 & 50.7$\pm$0.2 & 64.6$\pm$0.1 \\
Luna-D & 72.4$\pm$0.0 & 70.8$\pm$0.0 & 71.0$\pm$0.0 & 50.9$\pm$0.0 & 46.5$\pm$0.0 & 62.3$\pm$0.0 \\
Gem-D & 74.4$\pm$0.0 & 72.7$\pm$0.0 & \textbf{72.5}$\pm$0.0 & 52.8$\pm$0.0 & \textbf{51.3}$\pm$0.0 & 64.7$\pm$0.0 \\
pplx & \textbf{75.1}$\pm$0.0 & 72.9$\pm$0.0 & 72.2$\pm$0.0 & 54.0$\pm$0.0 & 50.7$\pm$0.0 & \textbf{65.0}$\pm$0.0 \\
Drex & 74.3$\pm$0.3 & 72.9$\pm$0.4 & 71.6$\pm$0.4 & \textbf{54.1}$\pm$0.1 & 50.1$\pm$0.3 & 64.6$\pm$0.1 \\
\noalign{\vskip 2pt}\hdashline\noalign{\vskip 1pt}
\multicolumn{7}{c}{\textit{Generative listwise rerankers}} \\[1pt]
Luna & 73.4$\pm$0.7 & 71.8$\pm$0.4 & 70.6$\pm$0.7 & 51.4$\pm$0.7 & 49.9$\pm$0.7 & 63.4$\pm$0.4 \\
Haiku & 73.8$\pm$0.7 & 70.2$\pm$0.6 & 69.9$\pm$0.5 & 49.6$\pm$0.6 & 47.6$\pm$0.2 & 62.2$\pm$0.2 \\
\bottomrule
\end{tabular}
\end{table}

Table~\ref{tab:repeats} reports five runs of eight selected DL configurations on all 308 queries, holding prompts, margins, candidate pools, and 1,024-token inputs fixed.
Across the five-track averages, sample standard deviations are 0.0--0.1 points for the six decision models, compared with 0.4 for Luna and 0.2 for Haiku.
Luna Decisions, Gemini, and pplx-decider reproduce the same effectiveness across all five runs.
Variation is larger on individual tracks, which have fewer queries, with maximum standard deviations of 0.4 for decision models and 0.7 for the generative baselines.

\section{Conclusion and Future Work}
Our study shows that decision models can rerank effectively at low cost without task-specific fine-tuning.
Across 24 datasets, they generally outperform similarly priced generative listwise baselines, and the cheapest tested decision reranker exceeds both hosted pointwise baselines in effectiveness at 41--48\% lower API cost.
Decision reranking is attractive when effectiveness and cost dominate, while hosted pointwise rerankers remain faster.

Realizing this advantage requires careful prompt design and a ranking method that uses the resulting scores effectively.
Shared-context graded scoring is our recommended formulation: ten-candidate windows maximize DL effectiveness for all six decision models, while cost-aware selection favors ten or twenty.
Our BlitzRank++ algorithm turns these local comparisons into a final ranking, using score gaps and a cycle-breaking margin to resolve conflicting preferences while preserving near ties.
The gains over the original cycle policy show that numerical answers provide useful ranking information beyond their induced order.

These findings concern deployed models reranking BM25 top-100 candidates; undisclosed training data prevent confirming that all evaluation examples were unseen.
For applications where latency is a primary concern, future work should measure end-to-end performance under provider rate limits and realistic concurrency and use these measurements to select configurations.
This could favor different prompt formats, window sizes, or scheduling methods from those selected for effectiveness and cost.
Extending the evaluation to dense retrievers and different retrieval depths would test how broadly the observed trade-offs hold.
Finally, the success of shared-context graded scoring motivates training decision rerankers specifically for this formulation, improving both relevance estimation and score consistency across candidate subsets.

\begin{acks}
This research was supported in part by the Natural Sciences and Engineering Research Council of Canada (NSERC).
\end{acks}
\label{endofmain}

\begingroup
\renewcommand{\showeprint}[2][]{arXiv:#2}
% Keep the last reference together with a minimal leading adjustment.
\renewcommand{\bibfont}{\bibliofont\addtolength{\baselineskip}{-0.2pt}}
\bibliography{references}
\endgroup
\clearpage
\setcounter{topnumber}{\savedtopnumber}
\appendix
\onecolumn
\section{Detailed Results and Model Information}
\label{app:results}
Table~\ref{tab:collections} breaks down the headline results by dataset for TREC DL, BEIR, BRIGHT, and Mr. TyDi.
Each panel includes query counts and the equal-weight benchmark average.
Table~\ref{tab:models} lists model identifiers, local checkpoints, available parameter counts, and provider prices.

\medskip
\begin{table*}[!ht]
\centering
\caption{Per-dataset nDCG@10 ($\times100$) on (a) TREC DL, (b) BEIR, (c) BRIGHT, and (d) Mr. TyDi.
Queries gives the number of evaluated queries; Avg. is the equal-weight mean across datasets within each benchmark.
NFC denotes NFCorpus, and TQA-Q denotes TheoremQA-Questions.
Language codes denote Arabic, Russian, Korean, Thai, Telugu, and Swahili.}
\label{tab:collections}
\begin{subtable}[t]{0.48\textwidth}
\caption{TREC DL}
\label{tab:collections_dl}
\centering\tablefont
\setlength{\tabcolsep}{1.5pt}
\begin{tabular}{@{}l*{6}{c}@{}}
\toprule
Model & DL19 & DL20 & DL21 & DL22 & DL23 & Avg. \\
Queries & 43 & 54 & 53 & 76 & 82 & --- \\
\midrule
BM25 & 50.6 & 48.0 & 44.6 & 26.9 & 26.2 & 39.3 \\
\noalign{\vskip 2pt}\hdashline\noalign{\vskip 1pt}
\multicolumn{7}{c}{\textit{Decision models}} \\[1pt]
Jev & 74.4 & 72.3 & 71.9 & 51.5 & 49.0 & 63.8 \\
Liquid & 74.4 & \textbf{73.1} & 71.5 & 53.5 & 50.8 & 64.7 \\
Luna-D & 72.4 & 70.8 & 71.0 & 50.9 & 46.5 & 62.3 \\
Gem-D & 74.4 & 72.7 & \textbf{72.5} & 52.8 & \textbf{51.3} & 64.7 \\
pplx & 75.1 & 72.9 & 72.2 & 54.0 & 50.7 & \textbf{65.0} \\
Drex & 74.7 & \textbf{73.1} & 71.6 & \textbf{54.3} & 50.0 & 64.7 \\
\noalign{\vskip 2pt}\hdashline\noalign{\vskip 1pt}
\multicolumn{7}{c}{\textit{Generative listwise rerankers}} \\[1pt]
Luna & 73.6 & 72.2 & 70.3 & 51.8 & 51.0 & 63.8 \\
Haiku & 73.2 & 69.4 & 70.5 & 50.3 & 48.0 & 62.3 \\
\noalign{\vskip 2pt}\hdashline\noalign{\vskip 1pt}
\multicolumn{7}{c}{\textit{Pointwise rerankers}} \\[1pt]
Voyage & \textbf{75.9} & 72.5 & 70.3 & 53.9 & 48.5 & 64.2 \\
Cohere & 74.1 & 71.2 & 72.4 & 53.8 & 47.6 & 63.8 \\
Qwen3 & 73.2 & 66.6 & 66.8 & 51.2 & 45.5 & 60.6 \\
Nem. 3.5 & 72.9 & 70.7 & 69.4 & 52.6 & 46.0 & 62.3 \\
\bottomrule
\end{tabular}
\end{subtable}
\hfill
\begin{subtable}[t]{0.48\textwidth}
\caption{BEIR}
\label{tab:collections_beir}
\centering\tablefont
\setlength{\tabcolsep}{1.5pt}
\begin{tabular}{@{}l*{8}{c}@{}}
\toprule
Model & \shortstack{TREC\\COVID} & \shortstack{TREC\\News} & \shortstack{Robust\\04} & NFC & \shortstack{Sci\\Fact} & \shortstack{Sci\\Docs} & FiQA & Avg. \\
Queries & 50 & 57 & 200 & 200 & 200 & 200 & 200 & --- \\
\midrule
BM25 & 59.5 & 39.5 & 40.8 & 32.4 & 67.5 & 12.4 & 25.0 & 39.6 \\
\noalign{\vskip 2pt}\hdashline\noalign{\vskip 1pt}
\multicolumn{9}{c}{\textit{Decision models}} \\[1pt]
Jev & 84.6 & 49.8 & 67.6 & 38.9 & \textbf{82.2} & 20.3 & 46.4 & 55.7 \\
Liquid & 85.5 & \textbf{54.3} & \textbf{67.9} & 38.8 & 80.4 & 20.6 & 49.0 & 56.6 \\
Luna-D & 83.8 & 48.8 & 64.9 & 38.3 & 79.5 & 21.2 & 45.1 & 54.5 \\
Gem-D & 84.2 & 50.7 & 67.7 & 39.2 & 79.7 & 20.5 & 46.2 & 55.4 \\
pplx & \textbf{86.0} & 53.4 & 67.7 & 39.0 & 81.1 & 20.8 & 49.2 & 56.7 \\
Drex & 83.4 & \textbf{54.3} & 66.8 & \textbf{39.6} & 81.2 & 20.8 & 49.8 & 56.6 \\
\noalign{\vskip 2pt}\hdashline\noalign{\vskip 1pt}
\multicolumn{9}{c}{\textit{Generative listwise rerankers}} \\[1pt]
Luna & 83.9 & 48.7 & 66.2 & 39.1 & 81.5 & 19.7 & 46.8 & 55.1 \\
Haiku & 82.4 & 49.4 & 61.6 & 37.8 & 80.1 & 19.6 & 42.8 & 53.4 \\
\noalign{\vskip 2pt}\hdashline\noalign{\vskip 1pt}
\multicolumn{9}{c}{\textit{Pointwise rerankers}} \\[1pt]
Voyage & 85.8 & 52.1 & 66.0 & 38.8 & 79.2 & 19.9 & 51.3 & 56.1 \\
Cohere & 84.4 & 50.9 & 67.2 & 38.3 & 79.9 & 18.5 & 44.3 & 54.8 \\
Qwen3 & 84.6 & 51.8 & 60.5 & 37.8 & 80.4 & 21.1 & 46.5 & 54.7 \\
Nem. 3.5 & 85.3 & 53.1 & 64.6 & 39.2 & \textbf{82.2} & \textbf{22.5} & \textbf{53.3} & \textbf{57.2} \\
\bottomrule
\end{tabular}
\end{subtable}
\par\medskip
\begin{subtable}[t]{0.48\textwidth}
\caption{BRIGHT}
\label{tab:collections_bright}
\centering\tablefont
\setlength{\tabcolsep}{1.5pt}
\begin{tabular}{@{}l*{7}{c}@{}}
\toprule
Model & \shortstack{Earth\\Sci.} & Psych. & Robot. & \shortstack{Leet\\Code} & Pony & \shortstack{TQA\\Q} & Avg. \\
Queries & 116 & 101 & 101 & 142 & 112 & 194 & --- \\
\midrule
BM25 & 27.9 & 13.4 & 10.9 & 24.7 & 4.3 & 7.3 & 14.8 \\
\noalign{\vskip 2pt}\hdashline\noalign{\vskip 1pt}
\multicolumn{8}{c}{\textit{Decision models}} \\[1pt]
Jev & \textbf{48.5} & 32.7 & 27.4 & 33.9 & 18.3 & 14.3 & 29.2 \\
Liquid & 44.9 & 35.1 & 26.5 & 32.2 & 15.0 & 13.8 & 27.9 \\
Luna-D & 47.3 & 33.0 & 28.2 & 30.8 & 18.2 & 13.4 & 28.5 \\
Gem-D & 47.9 & 33.1 & \textbf{29.3} & 31.3 & 15.7 & 14.0 & 28.6 \\
pplx & 47.1 & \textbf{36.3} & 28.7 & \textbf{34.8} & 12.4 & 14.1 & 28.9 \\
Drex & \textbf{48.5} & 35.1 & 26.9 & 34.6 & \textbf{20.0} & 14.2 & \textbf{29.9} \\
\noalign{\vskip 2pt}\hdashline\noalign{\vskip 1pt}
\multicolumn{8}{c}{\textit{Generative listwise rerankers}} \\[1pt]
Luna & 46.9 & 33.4 & 28.7 & 31.5 & 14.8 & \textbf{15.2} & 28.4 \\
Haiku & 39.2 & 28.4 & 22.5 & 29.5 & 8.1 & 14.1 & 23.6 \\
\noalign{\vskip 2pt}\hdashline\noalign{\vskip 1pt}
\multicolumn{8}{c}{\textit{Pointwise rerankers}} \\[1pt]
Voyage & 44.5 & 31.0 & 25.0 & 29.2 & 18.0 & 13.3 & 26.8 \\
Cohere & 42.0 & 32.4 & 26.2 & 33.2 & 14.9 & 13.7 & 27.1 \\
Qwen3 & 36.5 & 27.8 & 24.5 & 30.0 & 11.6 & 12.3 & 23.8 \\
Nem. 3.5 & 39.2 & 25.9 & 24.5 & 28.0 & 10.0 & 12.9 & 23.4 \\
\bottomrule
\end{tabular}
\end{subtable}
\hfill
\begin{subtable}[t]{0.48\textwidth}
\caption{Mr. TyDi}
\label{tab:collections_mrtydi}
\centering\tablefont
\setlength{\tabcolsep}{1.5pt}
\begin{tabular}{@{}l*{7}{c}@{}}
\toprule
Model & ar & ru & ko & th & te & sw & Avg. \\
Queries & 200 & 200 & 200 & 200 & 200 & 200 & --- \\
\midrule
BM25 & 45.2 & 32.2 & 29.1 & 45.9 & 51.8 & 42.8 & 41.2 \\
\noalign{\vskip 2pt}\hdashline\noalign{\vskip 1pt}
\multicolumn{8}{c}{\textit{Decision models}} \\[1pt]
Jev & 70.4 & 55.1 & 51.6 & 75.1 & 80.8 & 68.4 & 66.9 \\
Liquid & \textbf{73.5} & 57.8 & 52.3 & 76.8 & 80.5 & \textbf{70.1} & \textbf{68.5} \\
Luna-D & 72.0 & 55.5 & 51.3 & 74.5 & 79.8 & 67.3 & 66.7 \\
Gem-D & 70.8 & 55.7 & 50.2 & 73.0 & 81.3 & 69.4 & 66.7 \\
pplx & 70.9 & 55.7 & 52.5 & 75.9 & 78.8 & 67.9 & 67.0 \\
Drex & 73.3 & \textbf{58.0} & \textbf{54.0} & 77.0 & 79.9 & 68.6 & \textbf{68.5} \\
\noalign{\vskip 2pt}\hdashline\noalign{\vskip 1pt}
\multicolumn{8}{c}{\textit{Generative listwise rerankers}} \\[1pt]
Luna & 71.2 & 56.6 & 50.3 & 74.4 & 81.3 & 67.4 & 66.9 \\
Haiku & 71.7 & 53.8 & 50.1 & 73.2 & 80.9 & 68.8 & 66.4 \\
\noalign{\vskip 2pt}\hdashline\noalign{\vskip 1pt}
\multicolumn{8}{c}{\textit{Pointwise rerankers}} \\[1pt]
Voyage & 73.0 & 56.9 & 52.5 & 76.4 & 81.2 & 67.5 & 67.9 \\
Cohere & 67.0 & 54.8 & 53.0 & 74.1 & 80.1 & 60.0 & 64.8 \\
Qwen3 & 73.4 & 57.2 & 52.6 & 77.1 & \textbf{81.9} & 64.5 & 67.8 \\
Nem. 3.5 & \textbf{73.5} & 57.7 & 51.4 & \textbf{77.6} & 81.8 & 67.7 & 68.3 \\
\bottomrule
\end{tabular}
\end{subtable}
\end{table*}

\clearpage
\twocolumn[{\begin{minipage}{\textwidth}
\captionof{table}{Model identifiers, versions or checkpoints, parameter counts, and provider prices as of December 10, 2026 (USD per million tokens; standard uncached rates).
Hosted models use OpenRouter; Drex\textquotesingle s prompt-configuration study uses Nace\textquotesingle s direct API.
$^\dagger$Qwen3 and Nemotron 3.5 are evaluated locally; ? indicates an undisclosed parameter count.}
\label{tab:models}
\label{tab:pricing}
\centering\tablefont
\setlength{\tabcolsep}{3pt}
\begin{tabular}{@{}llcrr@{}}
\toprule
Model & Evaluated model / revision & Params. & Input & Output \\
\midrule
\multicolumn{5}{c}{\textit{Decision models}} \\[1pt]
TypeSafe: Jev 1.14 & \href{https://openrouter.ai/typesafe/jev-1.14}{\texttt{typesafe/jev-1.14-20261014}} & ? & 0.042 & 0.000 \\
LiquidAI: d1.2-ultra & \href{https://openrouter.ai/liquid/d1.2-ultra}{\texttt{liquid/d1.2-ultra-20261116}} & ? & 0.042 & 0.000 \\
OpenAI: GPT-6 Luna Decisions & \href{https://openrouter.ai/openai/gpt-6-luna-decisions}{\texttt{openai/gpt-6-luna-decisions-20261006}} & ? & 0.100 & 0.000 \\
Google: Gemini Decision 1 & \href{https://openrouter.ai/google/gemini-decision-1}{\texttt{google/gemini-decision-1-20261111}} & ? & 0.100 & 0.000 \\
Perplexity: Decider V1.2 & \href{https://openrouter.ai/perplexity/pplx-decider-v1.2}{\texttt{perplexity/pplx-decider-v1.2-20261016}} & 27B & 0.020 & 0.000 \\
Drex Max (OpenRouter) & \href{https://openrouter.ai/nace-ai/drex-max}{\texttt{nace-ai/drex-max-20261016}} & \href{https://huggingface.co/nace-ai/drex-max-v1}{27B} & 0.060 & 0.000 \\
Drex Max (direct; \S\ref{sec:formats}) & \href{https://console.nace.ai/docs/drex/reference/models}{\texttt{drex-max-v1.2}} & ? & 0.040 & 0.000 \\
\noalign{\vskip 2pt}\hdashline\noalign{\vskip 2pt}
\multicolumn{5}{c}{\textit{Generative listwise rerankers}} \\[1pt]
OpenAI: GPT-6 Luna & \href{https://openrouter.ai/openai/gpt-6-luna}{\texttt{openai/gpt-6-luna}} & ? & 0.100 & 0.500 \\
Anthropic: Claude Haiku 5.5 & \href{https://openrouter.ai/anthropic/claude-haiku-5.5}{\texttt{anthropic/claude-haiku-5.5}} & ? & 0.100 & 0.500 \\
\noalign{\vskip 2pt}\hdashline\noalign{\vskip 2pt}
\multicolumn{5}{c}{\textit{Pointwise rerankers}} \\[1pt]
VoyageAI by MongoDB: rerank-3 & \href{https://openrouter.ai/mongodb/rerank-3}{\texttt{mongodb/rerank-3}} & ? & 0.050 & 0.000 \\
Cohere: Rerank 5 Pro & \href{https://openrouter.ai/cohere/rerank-5-pro}{\texttt{cohere/rerank-5-pro}} & $\sim$2B & 0.050 & 0.000 \\
Qwen3 Reranker 8B$^\dagger$ & \href{https://huggingface.co/Qwen/Qwen3-Reranker-8B/tree/77d193c7}{\texttt{77d193c7: Qwen/Qwen3-Reranker-8B}} & 8B & --- & --- \\
NVIDIA: Nemotron 3.5 Rerank 8B$^\dagger$ & \href{https://huggingface.co/nvidia/Nemotron-3.5-Rerank-8B-BF16/tree/a83e1ff1}{\texttt{a83e1ff1: nvidia/Nemotron-3.5-Rerank-8B-BF16}} & $\sim$8B & --- & --- \\
\bottomrule
\end{tabular}
\end{minipage}
\vspace{10pt}}]
\section{Prompt Examples}
\label{app:prompts}
Figures~\ref{fig:prompt_gs}--\ref{fig:prompt_sc} show decision prompts with $w=10$; ellipses omit repeated candidates and questions.
All formats include the query and candidate texts in \texttt{state}; GS also includes relevance-level definitions.
For isolated GS and YN, replace \texttt{passages} with a \texttt{passage} string and refer to ``the passage'' without an identifier.

\begingroup
\lstset{belowskip=0pt}
\captionsetup[figure]{position=bottom,skip=3pt}
\noindent\begin{minipage}{\columnwidth}
\begin{lstlisting}
{
  "state": { "query": "<query>",
    "passages": {
      "P1": "<candidate 1>", ...,
      "P10": "<candidate 10>" },
    "relevance_levels": {
      "Irrelevant": "Irrelevant: the passage has nothing to do with the query.",
      "Related": "Related: the passage seems related to the query but does not answer it.",
      "Highly relevant": "Highly relevant: the passage has some answer for the query, but the answer may be a bit unclear, or hidden amongst extraneous information.",
      "Perfectly relevant": "Perfectly relevant: the passage is dedicated to the query and contains the exact answer." }
  },
  "questions": {
    "P1": { "type": "score",
      "instructions": "How relevant is passage P1 to the query?",
      "criteria": ["Irrelevant", "Related",
                   "Highly relevant", "Perfectly relevant"] },
    ..., "P10": {...}
  }
}
\end{lstlisting}
\captionof{figure}{Graded scoring (GS) for ten candidates.}
\label{fig:prompt_gs}
\end{minipage}

\newpage
\noindent\begin{minipage}{\columnwidth}
\begin{lstlisting}
{ "state": { "query": "<query>",
    "passages": { "P1": "<candidate 1>", ...,
                  "P10": "<candidate 10>" } },
  "questions": {
    "P1": { "type": "noul",
      "instructions": "Is passage P1 relevant to the query?" },
    ..., "P10": {...}
  } }
\end{lstlisting}
\captionof{figure}{Yes/no scoring (YN) questions for ten candidates.}
\label{fig:prompt_yn}
\end{minipage}

\par\vspace{12pt}
\noindent\begin{minipage}{\columnwidth}
\begin{lstlisting}
{ "state": { "query": "<query>",
    "passages": { "P1": "<candidate 1>", ...,
                  "P10": "<candidate 10>" } },
  "questions": {
    "q1": { "type": "choice",
      "instructions": "Which of P1 or P2 is more relevant to the query?",
      "criteria": { "O1": "P1", "O2": "P2" } },
    ..., "q45": {...}
  } }
\end{lstlisting}
\captionof{figure}{Pairwise choice (PC) questions for the 45 candidate pairs in a ten-candidate window.}
\label{fig:prompt_pc}
\end{minipage}

\par\vspace{12pt}
\noindent\begin{minipage}{\columnwidth}
\begin{lstlisting}
{ "state": { "query": "<query>",
    "passages": { "P1": "<candidate 1>", ...,
                  "P10": "<candidate 10>" } },
  "questions": {
    "q1": { "type": "choice",
      "instructions": "Which of the passages above is the most relevant to the query?",
      "criteria": { "O1": "P1", ..., "O10": "P10" } }
  } }
\end{lstlisting}
\captionof{figure}{Setwise choice (SC) with ten candidate options.}
\label{fig:prompt_sc}
\end{minipage}
\par\endgroup

\label{endofpublicationappendix}
\label{endofappendix}

\end{document}